\documentclass[10pt,a4paper,twocolumn]{article}
\usepackage[margin=1.8cm,columnsep=0.65cm]{geometry}
\usepackage{amsmath,amssymb,mathtools,graphicx,booktabs,microtype}
\usepackage{float}
\usepackage{xurl}
\usepackage[hidelinks]{hyperref}
\usepackage[backend=biber,style=numeric,sorting=none,maxbibnames=5,giveninits=true,doi=true,isbn=false,url=false]{biblatex}
\newcommand{\FC}{\mathcal F_C}
\newcommand{\GeV}{\,\mathrm{GeV}}
\newcommand{\MeV}{\,\mathrm{MeV}}
\newcommand{\eeV}{\,\mathrm{eV}}
\newcommand{\mub}{\,\mu\mathrm{b}}
\title{Can Dark Baryons Explain Subthreshold $^{99m}\mathrm{Tc}$ Production?}
\author{Raoul Serao\\[3pt]\small Scuola Superiore Meridionale, Naples, Italy\\\small INFN, Sezione di Napoli, Naples, Italy}
\date{}
\begin{document}
\twocolumn[\begin{@twocolumnfalse}
\maketitle
\begin{abstract}
The recently reported subthreshold production of $^{99m}\mathrm{Tc}$
opens a new avenue for probing baryonic dark sectors. We investigate
an alternative to the bound-dineutron interpretation based on
baryon-number-conserving neutron-pair conversion into either a dark
scalar or a pair of dark fermions. Within an effective nuclear
response model, both mechanisms reproduce the seven corrected
cross sections included in the fit, identifying preferred mass and effective coupling
regions. Combining nuclear activation with halo-nucleus lifetimes,
we establish stringent consistency conditions on these portals,
requiring a hierarchy of nuclear transition amplitudes far beyond
that provided by geometric dilution alone in our estimate.
We further identify an exact kinematic degeneracy between dark
scalar emission and bound-dineutron production at equal mass and
effective response. Our results establish subthreshold nuclear
reactions and halo stability as complementary probes of
baryonic dark-sector interactions.
\end{abstract}
\noindent\textbf{Keywords:} baryonic dark sector; neutron-pair portal; subthreshold nuclear reactions; dark fermions; dark scalar
\vspace{1em}
\end{@twocolumnfalse}]

\section{Introduction}\label{sec:intro}

Understanding the nature of dark matter and its interactions with
ordinary matter remains one of the central challenges in fundamental
physics. Among the possible extensions of the Standard Model,
dark sectors carrying baryon number offer the possibility of a
direct connection between visible and dark matter
\cite{Hylo2010,Davoudiasl2015}. While conventional direct detection
strategies primarily rely on elastic scattering between dark matter
particles and ordinary matter
\cite{Fitzpatrick2012,Anand2014,Gresham2014,Bishara2016,SeraoOuchemhou2026,Capolupo2026},
baryonic dark sectors can open new reaction channels through the
conversion of ordinary nucleons into dark states, preserving the
total baryon number \cite{Davoudiasl2011}. Nuclear reactions therefore
provide a complementary framework for investigating dark-sector
interactions, independently of assumptions about the cosmological
dark matter abundance.

In this context, neutron portals have attracted considerable
attention in connection with exotic neutron decays and nuclear
transitions
\cite{Fornal2018,Fornal2020,FornalCapture,Cline2018,Tang2018},
with complementary constraints arising from weakly bound nuclei
\cite{LeJoubioux2024,Pfutzner2018} and neutron stars
\cite{Kouvaris2019,McKeen2018,Baym2018,Motta2018,Zhou2023}.
An alternative mechanism is the simultaneous conversion of two
neutrons into dark states, which does not require single-neutron
mixing. In particular, Lee et al. \cite{Lee2026} considered a neutral
scalar carrying two units of baryon number, coupled to a neutron
pair in the spin-singlet channel, and investigated its implications
for spontaneous nuclear recoils in dark matter detectors.
Such interactions can also modify the kinematic thresholds of
nuclear reactions, providing an independent opportunity to probe
the baryonic dark sector.

A particularly intriguing opportunity has emerged from the recent
measurements of Eggimann et al. \cite{Eggimann2026}, who reported
the production of $^{99m}\mathrm{Tc}$ through proton irradiation
of enriched $^{100}\mathrm{Mo}$ at energies below the nominal
$7.8\MeV$ threshold of the ordinary $(p,2n)$ reaction
\cite{Scholten1999}contaminating reaction channels and the high-energy tail of the
proton beam, the authors obtain a corrected cross section of
$0.52\pm0.10\mub$ at a nominal proton energy of $6.3\pm0.7\MeV$.
This anomalous production has been interpreted as possible evidence
for a bound dineutron
\cite{Migdal1973,Kadenko2020,Dzysiuk2024,Dzysiuk2025,Dzysiuk2026},
whose existence in free space remains an open question
\cite{Hammer2014,Nguyen2022,Beane2012,Kadenko2024,Trotter1999,Trotter2006}.
The inferred binding-energy interval also incorporates an independent
nucleosynthesis constraint specific to the dineutron hypothesis
\cite{Kneller2004}. However, the activation measurement identifies
the residual isotope rather than the emitted neutral system.
The observed subthreshold production therefore motivates the
investigation of alternative reaction channels beyond conventional
nuclear physics.

In this work, we propose a dark-sector interpretation of the
reported anomaly based on baryon-number-conserving neutron-pair
conversion. We consider two distinct mechanisms: the production
of a neutral scalar carrying baryon number two, extending the
phenomenological application of the portal introduced in
Ref.~\cite{Lee2026}, and the production of a pair of neutral Dirac
fermions, each carrying baryon number one. Both mechanisms lower
the reaction threshold when the total mass of the emitted dark
states is smaller than that of two free neutrons.

Within an effective nuclear response model, we show that both
portals reproduce the reported corrected cross sections and
identify their preferred mass and effective coupling regions.
By combining the activation data with the measured lifetimes
of halo nuclei, we derive stringent consistency conditions on
the nuclear transition amplitudes and demonstrate that geometric
dilution alone, within our estimate, cannot account for the
required hierarchy at the reference ordinary width. Furthermore,
we establish an exact kinematic degeneracy between dark scalar
emission and bound-dineutron production at equal mass and
effective nuclear response, and identify missing-mass and recoil
spectra as complementary observables for distinguishing
single-particle emission from dark fermion-pair production.
These results provide a phenomenological framework for testing
baryonic dark-sector interactions through induced nuclear reactions
and spontaneous nuclear transitions.

The paper is organized as follows. In Sec.~\ref{sec:model}, we
introduce the scalar and fermionic neutron-pair portals and derive
the corresponding production thresholds and transition rates.
In Sec.~\ref{sec:phen}, we investigate their phenomenological
implications, constrain the masses and effective couplings using
the activation data, examine the complementary constraints from
halo nuclei, and discuss the signatures distinguishing the
proposed reaction channels. Finally, in Sec.~\ref{sec:concl},
we present our conclusions.

\section{Dark Baryon Portals}\label{sec:model}

We consider two baryon-number-conserving neutron-pair portals.
In natural units ($\hbar=c=1$), let $n$ denote the neutron Dirac
field of mass $m_n$, $D$ a neutral complex scalar of mass $m_D$
and spin-parity $J^P=0^+$, and $\chi$ a neutral Dirac fermion
of mass $m_\chi$. Their baryon numbers are
$B(n)=B(\chi)=1$ and $B(D)=2$. The interaction Lagrangian is
\begin{equation}\label{eq:lag}
\begin{aligned}
\mathcal L_{\rm int}={}&g_D D^\dagger n^TC\gamma_5n\\
&+G_\chi(\chi^TC\gamma_5\chi)^\dagger
(n^TC\gamma_5n)+\mathrm{h.c.},\\
&\qquad G_\chi\equiv\frac{c_\chi}{\Lambda^2}.
\end{aligned}
\end{equation}
Here $g_D$ and $c_\chi$ are dimensionless couplings, $\Lambda$
is the effective interaction scale, $G_\chi$ has mass dimension
$-2$, $C$ is the charge-conjugation matrix, and $\gamma_5$
is the chirality matrix. The superscripts $T$ and $\dagger$
denote transposition and Hermitian conjugation, respectively,
while h.c. denotes the Hermitian conjugate of the interaction
terms.

The scalar operator was introduced in Ref.~\cite{Lee2026}.
Both operators conserve electric charge and baryon number and
select spin-singlet $S$-wave neutron pairs in the nonrelativistic
limit. A $\mathbb Z_2$ symmetry under which $\chi$ is odd and
all other fields are even forbids neutron--$\chi$ mixing.
The two interactions are considered independently.

\begin{figure}[!htbp]
 \centering
 \includegraphics[width=\linewidth]{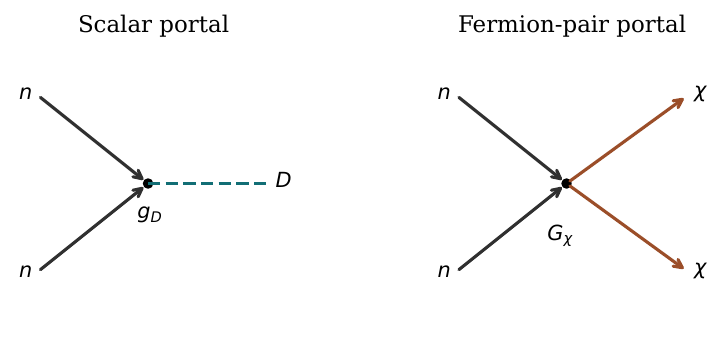}
 \caption{Neutron-pair conversion into a dark scalar $D$ (left)
 or two identical dark fermions $\chi$ (right). Scalar production
 for $m_D<2m_n$ requires an additional body to conserve
 energy and momentum, provided here by the recoiling nucleus.}
 \label{fig:vertices}
\end{figure}

The interactions in Eq.~\eqref{eq:lag} open the nuclear channels
\begin{align}
 p+{}^{100}\mathrm{Mo}
 &\longrightarrow{}^{99m}\mathrm{Tc}+D,\label{eq:rs}\\
 p+{}^{100}\mathrm{Mo}
 &\longrightarrow{}^{99m}\mathrm{Tc}+\chi+\chi.\label{eq:rf}
\end{align}
where $p$ denotes the incident proton. Let $X$ denote the emitted
dark system, with minimum invariant mass $M_X=m_D$ for the scalar
portal and $M_X=2m_\chi$ for the fermionic portal. We define the
mass deficit relative to two free neutrons as
\begin{equation}\label{eq:delta}
 \Delta=2m_n-M_X.
\end{equation}
For a stationary target of mass $M_A$, the squared center-of-mass
energy $s$ is
\begin{equation}
 s=(M_A+m_p)^2+2M_AT_p,
\end{equation}
where $m_p$ and $T_p$ are the proton mass and laboratory kinetic
energy, respectively. Denoting the invariant energy by
$W=\sqrt{s}$ and the residual isomer mass by $M_R$, the threshold
proton kinetic energy is
\begin{equation}\label{eq:thr}
\begin{aligned}
T_{\rm th}(\Delta)
&=\frac{(M_R+2m_n-\Delta)^2-(M_A+m_p)^2}{2M_A}\\
&=T_{\rm th}(0)-\frac{M_R+2m_n}{M_A}\Delta
+\frac{\Delta^2}{2M_A}.
\end{aligned}
\end{equation}
Here $T_{\rm th}(0)$ is the ordinary two-neutron emission
threshold. For the molybdenum target, a positive mass deficit
lowers the reaction threshold by approximately $\Delta$.

Using atomic mass differences \cite{Wang2021,Huang2021} and the
isomer excitation energy of $142.6836$ keV \cite{Browne2017},
we obtain thresholds of $7.799$ MeV for ground-state
$^{99}\mathrm{Tc}$ and $7.943$ MeV for $^{99m}\mathrm{Tc}$,
neglecting electron-binding corrections. We adopt
$T_{\rm th}(0)=7.943$ MeV for direct isomer production and
the published threshold of $7.8$ MeV \cite{Eggimann2026}
for the nominal ordinary-channel background subtraction.

\begin{figure}[!htbp]
 \centering
 \includegraphics[width=\linewidth]{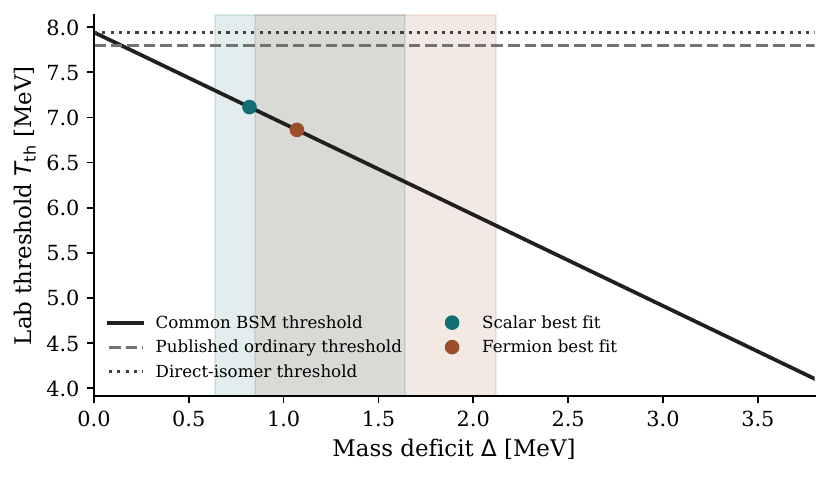}
 \caption{Production threshold as a function of the mass deficit
 $\Delta$. Shaded regions and markers denote the nominal
 one-parameter mass-deficit intervals and best-fit values from
 Sec.~\ref{sec:phen}. Horizontal lines indicate the published
 subtraction threshold and the direct isomer-production threshold.}
 \label{fig:thr}
\end{figure}

Proton capture produces an excited compound-nucleus configuration
$|C_N\rangle$ of $^{101}\mathrm{Tc}$, which undergoes neutron-pair
conversion into the residual isomer $|R\rangle$. The intrinsic
pair-removal form factor is
\begin{equation}\label{eq:form}
\begin{aligned}
\FC(\mathbf K)=\langle R|&\int d^3x\,
e^{-i\mathbf K\cdot\mathbf x}\\
&\times\psi_\downarrow(\mathbf x)
\psi_\uparrow(\mathbf x)|C_N\rangle,
\end{aligned}
\end{equation}
where $\psi_{\uparrow,\downarrow}$ are the nonrelativistic neutron
annihilation fields with spin up and down, $\mathbf x$ is the
intrinsic nuclear coordinate, and $\mathbf K$ is the total
three-momentum of the emitted dark system. For unit-normalized
intrinsic nuclear states, $\FC$ is dimensionless, with spin
projections and reduced transition strength included in
$|\FC|^2$. We treat $\FC$ as constant over the fitted energy
range, using the same normalization convention for both portals.
Its magnitude remains an independent nuclear-structure input.

The leading nonrelativistic reduction of the neutron bilinear
$n^TC\gamma_5n$ has magnitude $2\psi_\downarrow\psi_\uparrow$.
With relativistically normalized external nuclear states, the
scalar transition amplitude has magnitude
$4|g_D|\sqrt{WM_R}|\FC|$. The corresponding partial decay width
$\Gamma_D$ is
\begin{equation}\label{eq:gs}
\begin{aligned}
\Gamma_D(W)&=|g_D\FC|^2 K_D(W),\\
K_D(W)&=\frac{2M_R}{\pi W}
p(W,M_R,m_D)\,\Theta(Q),
\end{aligned}
\end{equation}
where $K_D$ is the scalar phase-space kernel,
$Q=W-M_R-M_X$ is the available energy, and $\Theta$ is the
Heaviside step function. The two-body center-of-mass momentum
for a parent of invariant mass $x$ and daughter masses $a$
and $b$ is
\begin{equation}
 p(x,a,b)=\frac{\lambda^{1/2}(x^2,a^2,b^2)}{2x},
\end{equation}
where
\begin{equation}
 \lambda(u,v,w)=u^2+v^2+w^2-2uv-2uw-2vw
\end{equation}
is the K\"all\'en function, with $u$, $v$, and $w$ denoting
squared-mass arguments. The momentum vanishes below the physical
threshold.

For the fermionic portal, the spin-summed squared bilinear
associated with the emitted identical fermions is $8M^2$,
where $M$ is their invariant mass. Including the identical-particle
symmetry factor $1/2!$, the partial decay width
$\Gamma_{\chi\chi}$ is
\begin{equation}\label{eq:gfexact}
\begin{aligned}
\Gamma_{\chi\chi}(W)={}&|G_\chi\FC|^2
\frac{2M_R}{\pi^3 W}\\
&\times\int_{2m_\chi}^{W-M_R}dM\,
M^2p(W,M_R,M)\\
&\qquad\times p(M,m_\chi,m_\chi),
\end{aligned}
\end{equation}
with $\Gamma_{\chi\chi}=0$ for $Q<0$. Defining the fermionic
phase-space kernel $K_\chi$ through
\begin{equation}
 \Gamma_{\chi\chi}(W)=|G_\chi\FC|^2K_\chi(W),
\end{equation}
its near-threshold approximation for $Q\ll m_\chi$ reads
\begin{align}\label{eq:gf}
 K_\chi(W)&\simeq\frac{2}{\pi^2}
 (\mu_K\mu_k)^{3/2}Q^2\Theta(Q),\\
 \mu_K&=\frac{2m_\chi M_R}{M_R+2m_\chi},
 \qquad
 \mu_k=\frac{m_\chi}{2}.\nonumber
\end{align}
Here $\mu_K$ is the reduced mass of the dark pair and residual
nucleus, while $\mu_k$ is the reduced mass of the two dark
fermions.

The kernels $K_D$ and $K_\chi$ have mass dimensions one and
five, respectively, ensuring that both partial widths have
mass dimension one. For regular $S$-wave amplitudes, the
near-threshold behaviour is therefore
\begin{equation}
 \Gamma_D\propto Q^{1/2},
 \qquad
 \Gamma_{\chi\chi}\propto Q^2,
\end{equation}
consistent with the corresponding threshold laws
\cite{Wigner1948}. The near-threshold fermionic kernel differs
from the exact result by less than $0.4\%$ on the tested
daughter-mass grid for $Q$ between $0.01$ and $5$ MeV.
\section{Constraints on Dark Baryon Portals}\label{sec:phen}

In the small-branching limit, the production cross section
$\sigma_X$ for the dark final state $X=D,\chi\chi$ is
\begin{equation}\label{eq:sigma}
 \sigma_X(T_p)\simeq\sigma_{\rm form}(T_p)
 \frac{\Gamma_X(W)}{\Gamma_{\rm SM}},
\end{equation}
where $\sigma_{\rm form}$ is the compound-nucleus formation
cross section, $\Gamma_X$ is the dark partial
width, and $\Gamma_{\rm SM}$ is the effective ordinary width,
assumed constant over the fitted energy range.
Equation~\eqref{eq:sigma} holds for
$\Gamma_X\ll\Gamma_{\rm SM}$.

For emission in relative $S$ waves into the isomer with
spin-parity $J_R^P=1/2^-$ \cite{Browne2017}, we select the
compound-nucleus channel $J^P=1/2^-$, populated through the
proton orbital partial wave $\ell=1$. The formation cross
section in the finite-radius barrier approximation is
\begin{equation}\label{eq:formxs}
 \sigma_{\rm form}(T_p)=\frac{\pi}{k_p^2}
 \exp\!\left[-2\int_{R_0}^{r_t}dr\,
 \sqrt{2\mu_p\left(V_\ell(r)-E_{\rm cm}\right)}\right],
\end{equation}
where $k_p=p(W,M_A,m_p)$ is the incident center-of-mass
momentum, $\mu_p=M_Am_p/(M_A+m_p)$ is the proton--target
reduced mass, and $E_{\rm cm}\simeq M_AT_p/(M_A+m_p)$ is
the center-of-mass kinetic energy. The effective radial
potential and absorption radius are
\begin{equation}
 V_\ell(r)=\frac{42\alpha}{r}
 +\frac{\ell(\ell+1)}{2\mu_p r^2},\qquad
 R_0=r_0(100^{1/3}+1),
\end{equation}
where $r$ is the proton--target separation, $\alpha$ is the
fine-structure constant, and $42$ and $100$ are the proton
and mass numbers of the target nucleus. The nuclear radius
parameter is $r_0=1.2$ fm in the central fit. The outer
turning point $r_t$ satisfies $V_\ell(r_t)=E_{\rm cm}$,
and the integral in Eq.~\eqref{eq:formxs} vanishes for
$r_t\le R_0$. The selected channel has unit spin statistical
weight. We assume strong absorption inside $R_0$ and direct
isomer production, neglecting gamma feeding and microscopic
compound-nucleus effects \cite{Koning2003}.

We define the effective portal strengths
\begin{equation}\label{eq:strengths}
\begin{aligned}
 h_D&=|g_D\FC|\sqrt{\frac{\Gamma_0}{\Gamma_{\rm SM}}},\\
 h_\chi&=|G_\chi\FC|\sqrt{\frac{\Gamma_0}{\Gamma_{\rm SM}}},
\end{aligned}
\end{equation}
where $\Gamma_0=1\eeV$ is a reference width rather than a
measured nuclear width. The scalar strength $h_D$ is
dimensionless, while $h_\chi$ has mass dimension $-2$.
Equation~\eqref{eq:sigma} becomes
$\sigma_X=\sigma_{\rm form}h_X^2K_X/\Gamma_0$, where
$(h_X,K_X)=(h_D,K_D)$ for the scalar portal and
$(h_X,K_X)=(h_\chi,K_\chi)$ for the fermionic portal.

We restrict the phenomenological analysis to irradiations satisfying
$E_i+u_{E,i}<T_0$, where $E_i$ is the nominal proton energy,
$u_{E,i}$ is its published uncertainty, and $T_0=7.8\MeV$ is the
nominal ordinary reaction threshold adopted in Ref.~\cite{Eggimann2026}.
This selection limits the analysis to the energy region below the
opening of the ordinary two-neutron emission channel at the level
of the quoted energy uncertainties. Targets 1 and 2 do not satisfy
this criterion, while target 7 was proton-blocked. The seven
selected corrected cross sections, including those compatible with
zero, are reported in Table~\ref{tab:data}.

\begin{table*}[!t]
 \centering\small
 \caption{Reported corrected cross sections
 \cite{Eggimann2026} and best-fit predictions for the two
 portals. $E_i$, $u_{E,i}$ and $w_i$ denote the nominal
 proton energy, published energy uncertainty and reconstructed
 straggling width of irradiation $i$, respectively.
 Cross sections are in $\mu$b and energies in MeV.
 Predictions include the calibration-dependent residual
 ordinary background.}
 \label{tab:data}
 \begin{tabular}{@{}rrrrrrr@{}}
 \toprule
 Target & $E_i$ & $u_{E,i}$ & $w_i$ & Data
 & Scalar & Fermion pair\\
 \midrule
 3 & 6.9 & 0.7 & 0.335 & $15.0\pm1.4$ & 14.90 & 14.92\\
 4 & 6.7 & 0.7 & 0.329 & $3.8\pm2.3$ & 4.53 & 4.45\\
 5 & 6.3 & 0.7 & 0.363 & $0.52\pm0.10$ & 0.518 & 0.521\\
 6 & 6.0 & 0.8 & 0.368 & $0.08\pm0.07$ & 0.065 & 0.069\\
 8 & 4.5 & 1.0 & 0.471 & $0.03\pm0.06$ & $<10^{-5}$ & $<10^{-5}$\\
 9 & 6.8 & 0.4 & 0.318 & $5.04\pm0.29$ & 4.650 & 4.648\\
 10 & 6.8 & 0.4 & 0.318 & $4.38\pm0.24$ & 4.650 & 4.649\\
 \bottomrule
 \end{tabular}
\end{table*}

We describe the proton energy distribution of irradiation
$i$ by a normalized Gaussian $f_i(T_p;\bar E_i,w_i)$,
where $\bar E_i$ is the shifted mean energy and $w_i$ is the
straggling width. Since the original simulated spectra
\cite{Battistoni2015} and separate straggling uncertainties
are unavailable, we reconstruct $w_i$ from the published
background fractions. Denoting by $f_{\gamma,i}$ and $f_{>,i}$
the fractions of measured activity attributed to radiative
capture and ordinary reactions induced by the high-energy
beam tail, respectively, the nominal ordinary tail
contribution is
\begin{equation}\label{eq:b}
 b_i^{(0)}=
 \frac{f_{>,i}}{1-f_{\gamma,i}-f_{>,i}}\,y_i,
\end{equation}
where $y_i$ is the reported corrected cross section.

We approximate the ordinary $(p,2n)$ excitation function
\cite{Otuka2014,Iwamoto2023,Tarkanyi2019} as
$\sigma_{2n}(T_p)=C_0(T_p-T_0)^2\Theta(T_p-T_0)$,
where $T_0=7.8\MeV$ is the nominal subtraction threshold
and $C_0=3\times10^4\,\mu\mathrm b\,\mathrm{MeV}^{-2}$
is the central normalization. The straggling width $w_i$
is determined by solving
\begin{equation}
 \int dT_p\,f_i(T_p;E_i,w_i)\sigma_{2n}(T_p)
 =b_i^{(0)},
\end{equation}
using the analytic Gaussian second moment. This procedure
reproduces the nominal tail by construction. We also consider
$C_0=1\times10^4$ and
$6\times10^4\,\mu\mathrm b\,\mathrm{MeV}^{-2}$,
and $T_0=7.943\MeV$, to test the sensitivity to the
background model.

Correlated calibration shifts are included through
$\bar E_i=E_i+z_{c(i)}s_i$, where
$s_i=\sqrt{\max(0,u_{E,i}^2-w_i^2)}$ is the inferred
systematic energy uncertainty. The dimensionless nuisance
parameters $z_1$ and $z_2$ have unit Gaussian penalties,
and the irradiation campaign index $c(i)$ equals 1 for
targets 3--8 and 2 for targets 9 and 10. The predicted
corrected cross section is
\begin{equation}\label{eq:pred}
\begin{aligned}
 \hat y_i={}&\int dT_p\,f_i(T_p;\bar E_i,w_i)
 \sigma_X(T_p)\\
 &+b_i(\bar E_i,w_i)-b_i^{(0)},
\end{aligned}
\end{equation}
where
$b_i(\bar E_i,w_i)=
\int dT_p\,f_i(T_p;\bar E_i,w_i)\sigma_{2n}(T_p)$
is the ordinary tail contribution at the shifted calibration.
The radiative-capture subtraction is kept fixed.
The dark-signal convolution is evaluated over the interval
$0.01$--$18$ MeV with a step of $0.01$ MeV.

The fit minimizes the statistic
\begin{equation}\label{eq:chi2}
 \chi^2(\Delta,h_X,z_1,z_2)=
 \sum_i\frac{[y_i-\hat y_i]^2}{\delta y_i^2}
 +z_1^2+z_2^2,
\end{equation}
where $\delta y_i$ is the published uncertainty on $y_i$.
At fixed $\Delta$, $z_1$ and $z_2$, the minimization over
$h_X^2\ge0$ is performed analytically. We scan
$\Delta=0$--$7.8$ MeV with a step of $0.01$ MeV and
$z_1,z_2\in[-3,3]$ with a step of $0.025$.

After profiling over the nuisance parameters, we define
$\Delta\chi^2=\chi^2-\chi^2_{\min}$, where $\chi^2_{\min}$
is the global minimum. Nominal 95\% regions correspond to
$\Delta\chi^2\le3.84$ for one parameter and
$\Delta\chi^2\le5.99$ for two parameters
\cite{Wilks1938,Cowan2011}. These regions are conditional
on the reconstructed proton spectra, the effective nuclear
response and diagonal Gaussian cross-section uncertainties.
The experimental covariance and count likelihood are
unavailable.

\begin{figure}[!htbp]
 \centering
 \includegraphics[width=\linewidth]{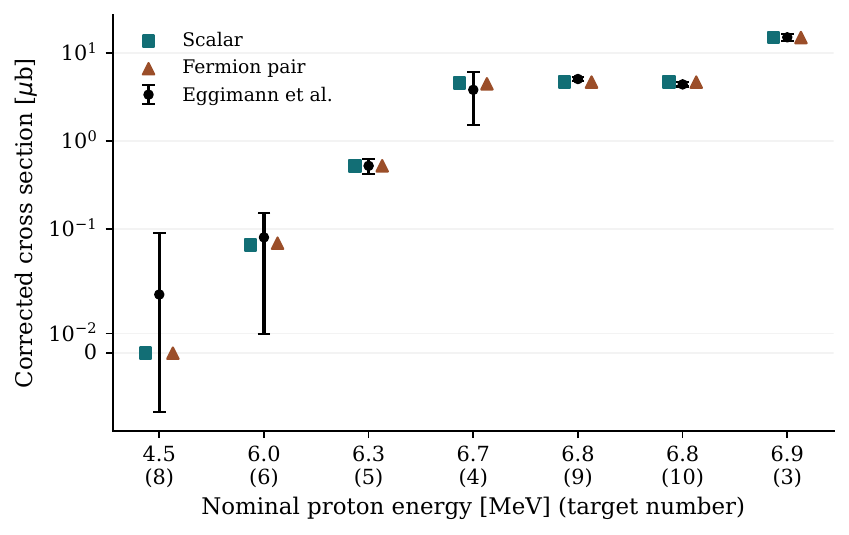}
 \caption{Reported corrected cross sections and best-fit
 predictions for the scalar and fermion-pair portals,
 including beam smearing and calibration-dependent background
 corrections. A symmetric logarithmic vertical scale retains
 the low-yield measurements. Target numbers identify distinct
 irradiations at the same nominal energy. Horizontal energy
 uncertainties are included in the forward model.}
 \label{fig:rates}
\end{figure}

Both portals reproduce the reported corrected cross sections,
as shown in Fig.~\ref{fig:rates}. The scalar fit gives
$\chi^2_{\min}=3.568$ at $\Delta_D=0.82\MeV$, while the
fermionic fit gives $\chi^2_{\min}=3.498$ at
$\Delta_\chi=1.07\MeV$, where $\Delta_D=2m_n-m_D$ and
$\Delta_\chi=2m_n-2m_\chi$. The activation data do not
discriminate between the two portals.

Extrapolation to target 2, at $7.5\pm0.6\MeV$, yields cross
sections of $0.288$ mb and $0.282$ mb for scalar and fermion-pair
emission, respectively, below the reported corrected value of
$3.19\pm0.22$ mb \cite{Eggimann2026}. This irradiation lies outside
the selected energy region, where the opening of the ordinary
two-neutron emission channel and its interplay with the nuclear
response require a more detailed treatment. The present analysis
therefore does not establish a simultaneous description of the
deeply subthreshold and near-threshold regimes.

Within the adopted background model, the zero-strength
hypothesis gives $\chi^2=25.63$. This difference does not
establish a discovery significance, since the dark mass
is unidentified under the null hypothesis. At a nominal
proton energy of $6.3$ MeV, the scalar and fermionic dark
contributions are $0.494\mub$ and $0.503\mub$, respectively.
For the central fits, $\Gamma_X/\Gamma_{\rm SM}$ remains
below $0.22\%$ and $1.27\%$, respectively, at incident
energies up to $9$ MeV, supporting the small-branching
approximation in Eq.~\eqref{eq:sigma}.

\begin{table*}[!t]
 \centering\small
 \caption{Best-fit parameters and nominal 95\% regions
 for the two portals. Mass and mass-deficit intervals
 are one-parameter profile intervals. Effective strength
 intervals are projections of the joint two-parameter
 regions and retain the mass--strength correlation of
 the underlying fit.}
 \label{tab:fit}
 \begin{tabular}{@{}lll@{}}
 \toprule
 Quantity & Scalar $D$ & Fermion $\chi$\\
 \midrule
 $\Delta$ best fit [MeV] & 0.82 & 1.07\\
 $\Delta$ interval [MeV] & $[0.64,1.64]$ & $[0.85,2.12]$\\
 Mass best fit [MeV] & 1878.311 & 939.030\\
 Mass interval [MeV] & $[1877.491,1878.491]$
 & $[938.505,939.140]$\\
 $\chi^2_{\min}$ & 3.568 & 3.498\\
 $h_X$ best fit & $6.44\times10^{-6}$
 & $4.16\times10^{-3}\,\mathrm{GeV}^{-2}$\\
 $h_X$ joint projection & $[6.46\times10^{-7},1.96\times10^{-5}]$
 & $[1.37\times10^{-4},1.42\times10^{-2}]\,\mathrm{GeV}^{-2}$\\
 \bottomrule
 \end{tabular}
\end{table*}

Table~\ref{tab:fit} summarizes the preferred masses and
effective portal strengths. The nucleosynthesis bound of
$2.5$ MeV on the conventional dineutron binding energy
\cite{Kneller2004} is not imposed on the dark mass deficit.
Varying $r_0$ between $1.1$ and $1.3$ fm and the ordinary
background parameters gives $\chi^2_{\min}=3.53$--$3.65$
for the scalar and $3.48$--$3.54$ for the fermion pair.
The envelopes of the nominal one-parameter mass intervals
are $1877.46$--$1878.63$ MeV and $938.40$--$939.21$ MeV,
respectively. These variations do not account for the full
nuclear and experimental systematic uncertainties.

\begin{figure}[!htbp]
 \centering
 \includegraphics[width=\linewidth]{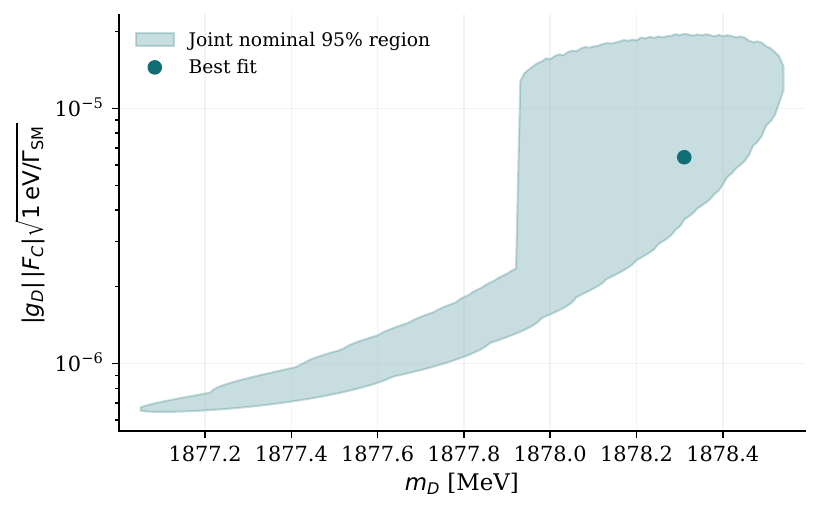}
 \caption{Joint nominal 95\% region in the scalar
 mass--strength plane after profiling over calibration
 uncertainties. The effective strength $h_D$ is defined in
 Eq.~\eqref{eq:strengths}. For $|\FC|=1$ and
 $\Gamma_{\rm SM}=1$ eV, the vertical axis corresponds to
 $|g_D|$. Other nuclear normalizations are related through
 Eq.~\eqref{eq:rescale}.}
 \label{fig:cs}
\end{figure}

\begin{figure}[!htbp]
 \centering
 \includegraphics[width=\linewidth]{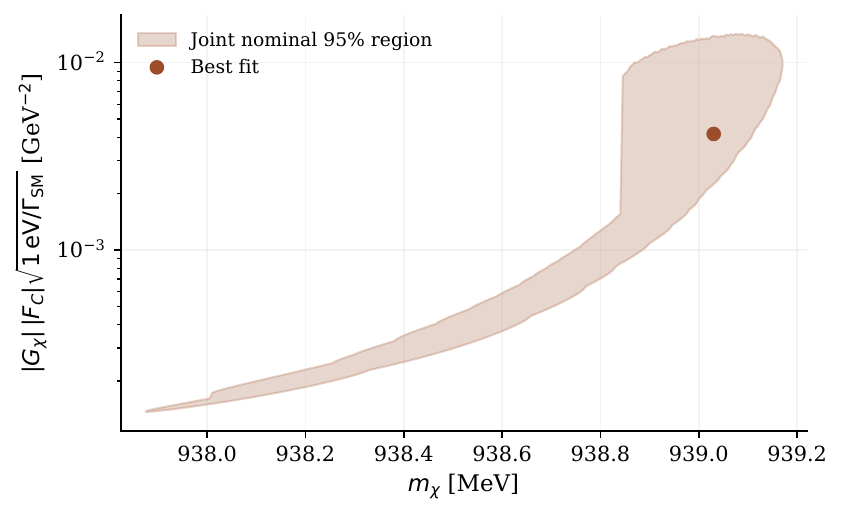}
 \caption{Joint nominal 95\% region in the fermion
 mass--strength plane, obtained as in Fig.~\ref{fig:cs}.
 The effective strength $h_\chi$ is defined in
 Eq.~\eqref{eq:strengths}. For $|\FC|=1$ and
 $\Gamma_{\rm SM}=1$ eV, the vertical axis corresponds to
 $|c_\chi|/\Lambda^2$.}
 \label{fig:cf}
\end{figure}

Figures~\ref{fig:cs} and \ref{fig:cf} show the joint
mass--strength regions. The best-fit microscopic couplings
are related to the nuclear response through
\begin{align}\label{eq:rescale}
 |g_D|&=\frac{6.44\times10^{-6}}{|\FC|}
 \sqrt{\frac{\Gamma_{\rm SM}}{1\eeV}},\\
 \left|\frac{c_\chi}{\Lambda^2}\right|
 &=\frac{4.16\times10^{-3}\,\mathrm{GeV}^{-2}}{|\FC|}
 \sqrt{\frac{\Gamma_{\rm SM}}{1\eeV}}.\nonumber
\end{align}
For the illustrative normalization $|\FC|=1$,
$\Gamma_{\rm SM}=1$ eV and $|c_\chi|=1$, these relations
give $|g_D|=6.44\times10^{-6}$ and $\Lambda\simeq15.5\GeV$.
At fixed $\Delta$, the activation cross section is invariant
under $|g_D|\to a|g_D|$ and $|\FC|\to|\FC|/a$, with
$a>0$ an arbitrary dimensionless factor. The same invariance
holds for $|G_\chi|$. Activation data therefore constrain
the effective portal strengths rather than the microscopic
couplings independently of the nuclear response.

The same interactions induce spontaneous dark emission
from nuclei with sufficiently small two-neutron separation
energy $S_{2n}(A,Z)$ \cite{Jensen2004,Hammer2017,Lin2026},
where $A$ and $Z$ are the nuclear mass and proton numbers.
The available decay energy is
\begin{equation}\label{eq:haloQ}
 Q_h=\Delta-S_{2n}(A,Z),
\end{equation}
where the index $h$ identifies the halo nucleus.
Emission is kinematically allowed for $Q_h>0$.

For $^{11}\mathrm{Li}$, the two-neutron separation energy
and half-life are $S_{2n}\simeq0.369$ MeV and $8.75$ ms,
respectively \cite{Smith2008,Wang2021,Kondev2021}.
For $^{6}\mathrm{He}$, the corresponding values are
$S_{2n}\simeq0.975$ MeV and $807.11$ ms
\cite{Wang2021,TUNLHe}. Both best-fit solutions allow dark
emission from $^{11}\mathrm{Li}$, whereas only the fermionic
best fit allows emission from $^{6}\mathrm{He}$.

The dark partial width $\Gamma_h^X$ cannot exceed the
measured total decay width,
$\Gamma_h^X\le\hbar\ln2/t_{1/2,h}$, where $t_{1/2,h}$
is the halo-nucleus half-life and $\hbar$ is restored
for conversion to seconds. We evaluate the kernels derived
in Sec.~\ref{sec:model} using the halo parent and daughter
masses and the corresponding intrinsic pair-removal matrix
element $\mathcal F_h$
\cite{Hagino2005,Tanihata1992,Goebel2019}.
The resulting bounds are reported in Table~\ref{tab:halo}.

\begin{table}[!htbp]
 \centering\small
 \caption{Conservative halo lifetime bounds on the
 coupling--response products at the respective best-fit
 masses. The matrix elements $\mathcal F_h$ are specific
 to each halo nucleus and differ from the activation
 response $\FC$.}
 \label{tab:halo}
 \begin{tabular}{@{}lll@{}}
 \toprule
 Parent & $|g_D\mathcal F_h|$
 & $|G_\chi\mathcal F_h|$ [GeV$^{-2}$]\\
 \midrule
 $^{11}\mathrm{Li}$ & $\le5.19\times10^{-11}$
 & $\le2.93\times10^{-8}$\\
 $^{6}\mathrm{He}$ & closed & $\le2.62\times10^{-8}$\\
 \bottomrule
 \end{tabular}
\end{table}

Combining the activation strengths in
Eq.~\eqref{eq:rescale} with the halo lifetime bounds
eliminates the microscopic couplings and yields
\begin{align}\label{eq:ratios}
 \left|\frac{\FC}{\mathcal F_{\rm Li}}\right|
 &\gtrsim 1.24\times10^5
 \sqrt{\frac{\Gamma_{\rm SM}}{1\eeV}}
 \qquad(\text{scalar}),\\
 \left|\frac{\FC}{\mathcal F_{\rm He}}\right|
 &\gtrsim 1.59\times10^5
 \sqrt{\frac{\Gamma_{\rm SM}}{1\eeV}}
 \qquad(\text{fermion pair}),\nonumber
\end{align}
where $\mathcal F_{\rm Li}$ and $\mathcal F_{\rm He}$
are the pair-removal matrix elements of $^{11}\mathrm{Li}$
and $^{6}\mathrm{He}$, respectively. For the fermionic
portal, the lithium lifetime also requires
$|\FC/\mathcal F_{\rm Li}|\gtrsim
1.42\times10^5\sqrt{\Gamma_{\rm SM}/(1\,\mathrm{eV})}$.

To extend these constraints over the full joint
mass--strength regions, we define the upper limit
$L_{X,h}(\Delta)$ on the halo coupling--response product,
\begin{equation}
 L_{X,h}(\Delta)=
 \left[\frac{\hbar\ln2}
 {t_{1/2,h}K_{X,h}(\Delta)}\right]^{1/2},
\end{equation}
where $K_{X,h}$ is the partial-width kernel for portal
$X$ evaluated at the halo parent and daughter masses.
For a kinematically closed channel, $L_{X,h}=\infty$.

Defining the activation-to-halo amplitude ratio
$R_h=|\FC/\mathcal F_h|$, compatibility with the halo
lifetimes requires
\begin{align}
 h_X&\le R_hL_{X,h}(\Delta)
 \sqrt{\frac{\Gamma_0}{\Gamma_{\rm SM}}},
 \label{eq:halojoint}\\
 \Gamma_{\rm SM}&\le
 \Gamma_0\min_h
 \left[\frac{R_hL_{X,h}(\Delta)}{h_X}\right]^2,
 \label{eq:gammamax}
\end{align}
where the minimum is taken over the halo nuclei considered.

These inequalities apply to each point $(\Delta,h_X)$
in the joint activation regions. For a common ratio
$R_h=R$, the required value of $R$ is determined by the
more restrictive halo lifetime bound.

\begin{figure}[!htbp]
 \centering
 \includegraphics[width=\linewidth]{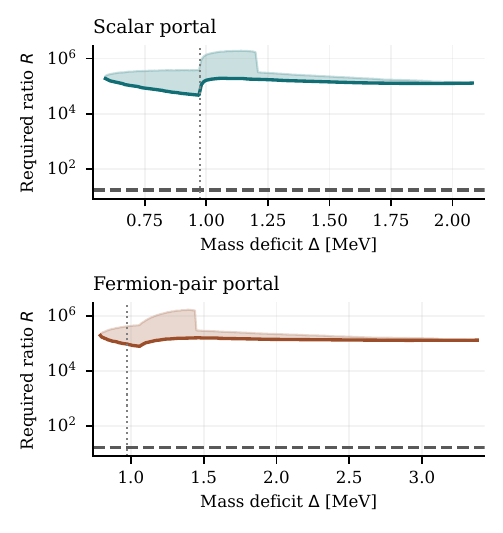}
 \caption{Required common activation-to-halo amplitude
 ratio $R$ across the joint nominal 95\% mass--strength
 regions for the scalar (top) and fermion pair (bottom),
 at $\Gamma_{\rm SM}=1$ eV. The lower edge of each shaded
 region gives the minimum required ratio at fixed $\Delta$.
 Points below this edge are incompatible with at least
 one halo lifetime. For other ordinary widths, the
 required ratios scale as
 $\sqrt{\Gamma_{\rm SM}/\Gamma_0}$. The dotted vertical
 line denotes the helium threshold, while the dashed
 horizontal line denotes the largest ratio obtained
 from the Gaussian dilution estimate.}
 \label{fig:halooverlap}
\end{figure}

Figure~\ref{fig:halooverlap} shows the required amplitude
ratios for $\Gamma_{\rm SM}=1$ eV. The joint mass-deficit
projections are $[0.59,2.08]$ MeV for the scalar and
$[0.79,3.38]$ MeV for the fermion pair.
The lithium channel is open throughout both regions,
whereas the helium channel opens for
$\Delta>S_{2n}(^{6}\mathrm{He})$.

Even at the most favourable points, compatibility with
the halo lifetimes requires $R\ge4.70\times10^4$ at
$\Delta=0.97$ MeV for the scalar and $R\ge7.87\times10^4$
at $\Delta=1.06$ MeV for the fermion pair. For unequal
ratios, at least one open halo channel must satisfy the
corresponding common-ratio requirement. Assuming equal
nuclear responses, Eq.~\eqref{eq:gammamax} instead gives
$\Gamma_{\rm SM}\le4.52\times10^{-10}$ eV and
$1.61\times10^{-10}$ eV, respectively, after optimizing
over the joint mass--strength regions.

The local neutron-pair operator probes the relative
wave function at zero neutron--neutron separation.
To estimate the suppression associated with the spatial
extension of halo nuclei, we consider the normalized
spin-singlet Gaussian relative wave function
\begin{equation}
 \varphi_b(\mathbf r)=
 \frac{e^{-r^2/(2b^2)}}{\pi^{3/4}b^{3/2}},
 \qquad
 \sqrt{\langle r^2\rangle}=\sqrt{\frac32}\,b,
\end{equation}
where $\mathbf r$ is the neutron--neutron separation vector,
$r=|\mathbf r|$, $b$ is the relative-coordinate length,
and $\sqrt{\langle r^2\rangle}$ is the root-mean-square
neutron separation. Holding the pair center-of-mass overlap,
spin and spectroscopic factors fixed, the zero-momentum
contact amplitude scales as $\varphi_b(0)$.
The geometric contribution to $R_h$ is therefore
\begin{equation}\label{eq:gaussratio}
 R_h^{\rm geom}=
 \left(\frac{b_h}{b_C}\right)^{3/2},
\end{equation}
where $b_h$ and $b_C$ are the relative-coordinate lengths
of the neutron pair in the halo and compound-nucleus
configurations, respectively.

The root-mean-square neutron separations are
$6.6\pm1.5$ fm in $^{11}\mathrm{Li}$ and
$5.9\pm1.2$ fm in $^{6}\mathrm{He}$
\cite{HaginoGeometry2007}. Taking their upper
one-standard-deviation values and the compact illustrative
configuration $b_C=1$ fm gives
$R_{\rm Li}^{\rm geom}\simeq17.0$ and
$R_{\rm He}^{\rm geom}\simeq14.0$, far below the required
amplitude hierarchy. Substituting these ratios into
Eq.~\eqref{eq:gammamax} gives maximal ordinary widths of
$1.31\times10^{-7}$ eV and $4.37\times10^{-8}$ eV for the
scalar and fermion pair, respectively, over their joint
mass--strength regions.

The Gaussian estimate isolates geometric dilution and
does not determine the microscopic nuclear matrix elements.
Spin-singlet correlations \cite{Hagino2005}, short-distance
regularization, finite-momentum overlaps and spectroscopic
factors can modify the contact amplitude independently
of the root-mean-square neutron separation.

The combined activation and halo data therefore strongly
disfavour local neutron-pair portals with comparable
reduced nuclear overlaps and ordinary widths near the
reference scale. Compatibility requires either a smaller
ordinary width or additional suppression of the halo
matrix elements. Establishing a viable common parameter
region requires independent calculations of these
nuclear quantities. The resulting constraints do not
constitute a model-independent exclusion. Moreover,
the single-neutron dark-decay search in $^{6}\mathrm{He}$
\cite{LeJoubioux2024} cannot directly constrain the
pair-conversion process considered here.

The scalar portal exhibits an exact kinematic degeneracy
with the bound-dineutron hypothesis. Let $B_{2n}$ be the
dineutron binding energy and $m_{2n}=2m_n-B_{2n}$ its mass.
For a spin-zero dineutron emitted in a relative $S$ wave,
the two-body phase space coincides with that of the
scalar portal for $m_D=m_{2n}$, or equivalently
$\Delta_D=B_{2n}$.

Assuming a constant reduced production amplitude and
a freely fitted effective normalization, the two
hypotheses yield identical excitation functions and
profiled likelihoods. The scalar fit therefore also
gives $B_{2n}=0.82$ MeV, with a nominal one-parameter
95\% interval of $[0.64,1.64]$ MeV.

For comparison, Ref.~\cite{Eggimann2026} reports
$1.5(7)\MeV\lesssim B_{2n}\lesssim2.5\MeV$,
combining the experimental threshold interpretation
with a nucleosynthesis constraint. At $B_{2n}=1.5$
and $2.5$ MeV, our profiled scalar $\Delta\chi^2$
values are $3.13$ and $7.05$, respectively.
This comparison is conditional on the adopted excitation
function and does not constitute a microscopic dineutron
calculation or a combined likelihood with nucleosynthesis.
The comparable fit quality of the fermionic portal
shows that activation data alone cannot distinguish
two-body from three-body final states within the
adopted response model.

The two final-state multiplicities can be distinguished
through the missing mass $M_{\rm miss}$, defined by
$M_{\rm miss}^2=(P_i-P_R)^2$, where $P_i$ is the total
initial four-momentum and $P_R$ is the residual nuclear
four-momentum. At fixed invariant energy $W$ and
identified residual nuclear state, scalar emission gives
$M_{\rm miss}=m_D$, whereas fermion-pair emission spans
$2m_\chi\le M_{\rm miss}\le W-M_R$.
For a constant nuclear response, Eq.~\eqref{eq:gfexact}
gives
\begin{equation}\label{eq:spectrum}
 \frac{d\Gamma_{\chi\chi}}{dM_{\rm miss}}
 \propto M_{\rm miss}^2
 p(W,M_R,M_{\rm miss})p(M_{\rm miss},m_\chi,m_\chi).
\end{equation}

For a halo nucleus at rest with mass $W$ and residual
nuclear mass $M_R$, the daughter recoil kinetic energy
$T_R$ is
\begin{equation}
 T_R=\frac{W^2+M_R^2-M_{\rm miss}^2}{2W}-M_R.
\end{equation}
At the best-fit masses, the scalar portal predicts
a $^{9}\mathrm{Li}$ recoil line at $82.3$ keV in
$^{11}\mathrm{Li}$ decay, whereas the fermionic portal
predicts a continuum ending at $128.0$ keV.
The fermionic portal also predicts a $^{4}\mathrm{He}$
recoil endpoint at $31.8$ keV in $^{6}\mathrm{He}$ decay.
These predictions are kinematic signatures rather than
detector-level rates.

The line--continuum distinction probes the multiplicity
of the emitted system independently of the overall
portal normalization. However, a missing-mass or recoil
line cannot distinguish a dark scalar from a bound
dineutron of equal mass. This requires independent
information on the emitted state's interactions, decay
products or nuclear formation amplitude.

Beyond nuclear activation, the adopted mass deficits permit pair
conversion in other sufficiently weakly bound nuclei. The scalar
is below the free two-neutron threshold, but this alone does not
ensure stability against baryon-number-conserving weak decays into
lighter ordinary states. The lightest fermion odd under the assumed
exact discrete symmetry is stable. In neutron-star matter, pair
conversion could modify chemical equilibrium, composition and the
equation of state if it is energetically and dynamically accessible.
Limits on single-neutron conversion
\cite{Kouvaris2019,McKeen2018,Baym2018,Motta2018,Zhou2023}
cannot be transferred directly to these pair operators, whose rates
depend on in-medium pair correlations and dark-sector interactions.
Neither cosmological stability of the scalar nor a relic abundance
is inferred here. A full study of the dark-sector and dense-matter
implications is left to future work.
\section{Conclusions}\label{sec:concl}

We have shown that the reported subthreshold production of
$^{99m}\mathrm{Tc}$ admits a dark-sector interpretation through
baryon-number-conserving neutron-pair conversion. Both scalar
and fermion-pair emission reproduce the seven corrected activation
cross sections included in the fit within the adopted nuclear response model,
favouring dark masses close to the ordinary baryonic thresholds.
This establishes a phenomenological alternative to the
bound-dineutron hypothesis and identifies subthreshold nuclear
reactions as a complementary probe of baryonic dark sectors.

The central result of this work is the connection between
induced nuclear activation and spontaneous dark emission from
weakly bound nuclei. Combining these processes, we derive
consistency conditions that correlate the dark particle masses,
effective portal strengths and nuclear transition amplitudes.
At the reference ordinary width of $1$ eV, compatibility with
halo-nucleus lifetimes requires an activation-to-halo amplitude
hierarchy of at least four orders of magnitude for both portals.
Our geometric dilution estimate falls several orders of magnitude
short of this requirement. These results strongly constrain local
neutron-pair conversion and identify the nuclear response and
compound-nucleus width as decisive quantities for establishing
the viability of a dark-sector interpretation.

We further establish an exact kinematic degeneracy between dark
scalar emission and bound-dineutron production at equal mass
and effective response, demonstrating that activation measurements
alone cannot establish the nature of the emitted state. Conversely,
the missing-mass line and continuum associated with scalar and
fermion-pair emission provide distinct kinematic signatures,
independently of the overall portal normalization.

Our findings extend the phenomenology of baryonic dark sectors
beyond conventional scattering and single-neutron conversion.
The interplay between reaction thresholds, nuclear lifetimes
and missing-mass spectra provides a unified framework for
constraining neutron-pair portals and investigating new
interactions between ordinary and dark baryonic matter.
\noindent\textbf{Data availability.} The numerical input is Table 3 of Ref.~\cite{Eggimann2026}.  No experimental event-level data, original FLUKA spectra, or experimental covariance matrix were used.
\section*{Acknowledgments}

The author acknowledges the support of the INFN Iniziative Specifiche QGSKY.
\printbibliography
\end{document}